\newcommand{\PaperTitle}{Toward Panel-Scale AI Systems}

\documentclass[10pt,sigconf,nonacm]{acmart}

\usepackage{graphicx}
\usepackage{xspace}
\usepackage{multirow}
\usepackage{booktabs}
\usepackage{tabularx}
\usepackage{tikz}
\usepackage{xcolor}
\usepackage{iftex}
\usepackage{threeparttable}
\usepackage{flushend}
\usepackage{etoolbox}
\makeatletter
\patchcmd{\@typeset@author@bx}{\@authorfont\@currentauthors\par}{\@authorfont\fontsize{10.5}{13}\selectfont{\def\par{\def\par{, }}\@currentauthors}\par}{}{}
\makeatother

\author{Jason~Miller}
\author{Haoxiang~Huang}
\author{Alex~Lozano}
\author{Boan~Fang}
\author{William~Taylor}
\author{Hakam~Atassi}
\author{Zhukun~Wang}
\author{Ziji~Chen}
\author{Mohan~Wang}
\author{Smita~Vijayakumar}
\author{Giovanni~Tretola}
\author{Peng~Qian}
\author{Aleksandar~Ristic-Smith}
\author{Kawsar~Ali}
\author{Patrick~Salter}
\author{Martin~Booth}
\author{Dominic~O'Brien}
\author{Konstantina~Vogiatzaki}
\author{Dan~Rogers}
\author{Amro~Awad}
\author{Noa~Zilberman}
\affiliation{\institution{University of Oxford}\city{Oxford}\country{United Kingdom}}

\renewcommand{\shortauthors}{Miller et al.}

\begin{document}

\title{\PaperTitle}

\begin{abstract}
Rapid growth in artificial intelligence (AI) models has made training and serving systems critical computing infrastructure.
Conventional datacenters meet growing resource demands by scaling outward, incurring an infrastructure tax through bandwidth mismatches and networking hardware. Panel-scale computing offers a different path to building larger computers by scaling inward, integrating heterogeneous components within a large panel. Advances in packaging let independently manufactured chiplets be assembled across larger substrates, while emerging interconnects sustain high-bandwidth communication over longer distances. To illustrate what scaling inward enables, we model a system folding a 256-accelerator multi-rack cluster into a single panel that can accommodate a large language model of $3.2$~trillion parameters.
Compared with the reference multi-rack system, the panel delivers $1.56\times$ memory capacity and $16.0\times$ bisection bandwidth at $44.2\%$ lower power while providing the same peak computational throughput.
We suggest that panel-scale computing is a new architectural paradigm,  combining the scale and performance of distributed systems with the integration of a single computer.
\end{abstract}

\maketitle
\setlength{\emergencystretch}{2em}
\raggedbottom

\section{INTRODUCTION}
\label{sec:introduction}
The rapid evolution of artificial intelligence (AI) has shifted computing systems architecture from optimizing single-node deployments to large-scale distributed systems. As large language models (LLMs) grow, they increasingly require larger computing and memory resources. Modern approaches meet these demands by scaling outward, connecting servers across racks and across datacenter buildings. However, this approach suffers from energy inefficiencies and incurs data movement costs while limiting opportunities for system-wide co-design.

Historically, shifting application demands and interconnect limits have repeatedly redefined what constitutes a single computer. The Cray-1~\cite{russell1978cray1} supercomputer had a ``C''-shaped design to keep wires short enough for a $12.5$ nanosecond clock. The NASA Beowulf project~\cite{sterling1995beowulf} demonstrated how the co-design of commodity computers and software could be combined to form a parallel computing system. In 2009, Barroso and H\"{o}lzle~\cite{barroso2009datacenter} extended that philosophy to entire buildings, arguing that the datacenter itself should be designed as one computer. Google's B4~\cite{jain2013b4} pushed software-defined coordination further across geographically distributed datacenters. Each computing landmark has demanded a reconsideration of how the computer is organized and how its components operate together. However, these multi-site, warehouse-scale computers were primarily designed for cloud services, often running multiple independent tasks.

AI workloads place fundamentally different demands on these architectures. GPT-1~\cite{radford2018gpt}, released in 2018, had $117$ million parameters and was trained on a maximum of eight GPUs. Models have since grown to upwards of $3$ trillion total parameters, an increase of more than $25{,}000\times$ in less than a decade. Modern AI infrastructure now supports clusters of over $100{,}000$ GPUs.
At the same time, AI workloads are becoming increasingly diverse, with resource requirements that change across training and inference workloads. To meet these demands, modern AI systems continue the historical pattern of scaling outward. Reusing accelerator designs in deployments amortizes silicon development costs, while replicating standard server or rack configurations preserves existing software stacks. Yet as cluster costs and power double annually~\cite{pilz2025trends}, the growing market for AI systems creates an opportunity to fundamentally reconsider how these computers are designed.

But what if we also considered scaling inward? Rather than connecting more systems, we could create a single system that closely integrates resources that would otherwise be distributed across multiple physical nodes.
 We propose that recent advances in panel-scale packaging enable such an opportunity: \textit{panel-scale computing}.
Panel-scale computing explores the inward-scaling path by treating a large panel with hundreds to thousands of chiplets, or silicon dies, assembled on it as a single computer.
Panel-scale computing introduces a heterogeneous system, where independently manufactured chiplets such as accelerators, CPUs, and memory, share a single assembly substrate, with their communication and management organized around the panel.
Such a system could achieve high compute density, while reducing traditional memory and communication bottlenecks.
Thus, the panel represents a new class of computer that is assembled like a chip package, scaled similarly to a rack, and operated as one system.

Panel-scale computing is enabled by several recent technological developments. Heterogeneous integration allows components manufactured through different processes to be combined within one assembly, and larger packaging formats extend the area available.
 Cross-vendor die-to-die communication is becoming standardized, and modern cooling strategies support high-power density systems. However, making the panel a computer is a systems problem as much as a packaging problem. Physical integration alone does not determine how the panel's resources should be shared or how software should coordinate system execution. How such a computer should be designed, organized and operated remains an open question.

In this paper, we introduce panel-scale computing and discuss the motivation and technological developments that enable it. We examine how panel-scale systems differ from existing scaling approaches and discuss their architectural benefits. We then describe a reference architecture that integrates communication into the substrate and supports heterogeneous components. Building upon this architecture, we model a $256$-accelerator panel and compare it with existing rack-, pod-, and wafer-scale systems to establish its place in the computing paradigm. Lastly, we discuss some of the research challenges and opportunities that arise from panel-scale computing.

\section{MOTIVATION}
\label{sec:motivation}

\begin{figure}[tbp]
    \centering
    \includegraphics[width=\linewidth]{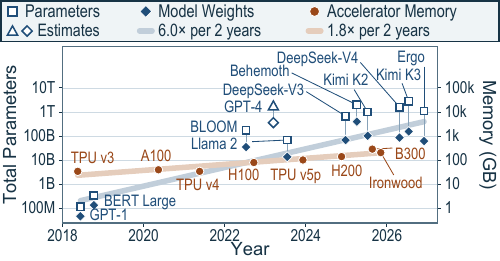}
    \caption{Growth in model parameter count and memory capacity per accelerator~\cite{pilz2025trends}.}
    \label{fig:motivation_1}
    \Description{Model parameters, checkpoint sizes, and per-accelerator memory plotted by year on logarithmic scales. Weight sizes grow faster than accelerator memory.}
    \vspace{-8pt}
\end{figure}

Two trends motivate panel-scale computing: frontier models have outgrown single accelerators, pushing systems to scale outward at a rising cost, and the diverse set of resources used by modern AI. Figure~\ref{fig:motivation_1} compares total parameters across recent models~\cite{pilz2025trends} with the memory capacity of modern accelerators. Model weights have grown roughly $6.0\times$ every two years, whereas accelerator memory capacity has grown by $1.8\times$. Because conventional accelerators tie computation and memory in fixed ratios, memory capacity grows with the number of accelerators, regardless of whether the additional compute was necessary. For example, an inference workload can use close to $100\%$ of an accelerator's memory capacity, but less than 40\% of its compute capacity~\cite{heo2024neupims}.

\begin{figure}[tbp]
    \centering
    \includegraphics[width=\linewidth]{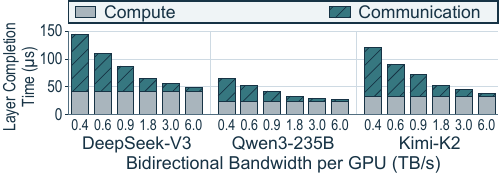}
    \caption{Simulated MoE layer completion time on a high-bandwidth domain of $256$ accelerators as interconnect bandwidth scales from $0.4~\mathrm{TB/s}$ to $6.0~\mathrm{TB/s}$.}
    \label{fig:motivation_2}
    \Description{Stacked bars show computation and communication time for DeepSeek-V3, Qwen3-235B, and Kimi-K2. Communication time falls as bidirectional bandwidth rises, while compute time stays constant for each model.}
    \vspace{-8pt}
\end{figure}

Scaling out the system is costly. When connecting many accelerators, the network becomes a primary bottleneck. Current AI systems are commonly arranged in a multi-tier network: a high-bandwidth scale-up domain connects accelerators within a server or rack; a scale-out network connects racks across the datacenter; and scale-across networks span multiple buildings. This hierarchy introduces bandwidth and latency mismatches. As a result, an infrastructure tax accumulates through additional networking hardware. As clusters scale beyond $100{,}000$ accelerators, communication latency between GPUs increases by up to $15\times$ within a building, and $30\times$ across buildings, relative to communication within a rack~\cite{zeng2026connecting}.

Even within the high-bandwidth domain, electrical interconnects struggle to meet communication demands while maintaining reach. Figure~\ref{fig:motivation_2} shows the results of packet-level inference simulation across three open-source Mixture-of-Experts (MoE) models on $256$ accelerators connected through a single nonblocking switching layer. We hold accelerator compute performance constant at that of an NVIDIA B200 while varying bidirectional bandwidth per GPU, which is natively $1.8~\mathrm{TB/s}$ on the B200. Layer completion time halves across all three models as bandwidth increases from $400~\mathrm{GB/s}$, equivalent to Google's TPU v5e, to $6.0~\mathrm{TB/s}$, shifting execution from communication-bound to compute-bound. The challenge, therefore, is to enable high bandwidth between accelerators as their number grows. Scaling inward provides opportunities to address this by integrating accelerators and their interconnect within a single panel.

Alongside these pressures, the growing diversity of AI workloads places varied demands on the computing architecture. Even within inference, resource requirements vary across phases: prefill is compute-intensive, while decode is often limited by memory bandwidth~\cite{patel2024splitwise}. NVIDIA combines GPUs with SRAM-based accelerators to execute different operations~\cite{aubrey2026groq}. Similarly, rack-scale systems are being combined with wafer-scale processors for phase-specific execution~\cite{rackandwaferscalesystem}. As hardware specialization extends to individual operations, the architecture of AI systems built from heterogeneous resources becomes the new challenge.

Resources within an accelerator package are integrated in fixed ratios, whereas combining resources beyond the package incurs steep infrastructure costs. This tension motivates scaling inward. Advances in heterogeneous integration~\cite{hou2017cowos} and panel-level packaging~\cite{braun2014foplp,kim2018foplp} facilitate this exploration.

\section{FROM CHIPS TO PANELS}
\label{sec:background}\label{sec:background_2}
\begin{figure}[tbp]
    \centering
    \includegraphics[width=\linewidth]{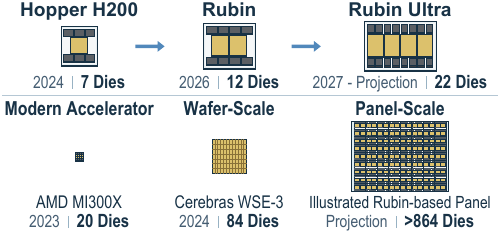}
    \caption{The architectural trend toward larger packages. Top: Number of dies over several generations of NVIDIA GPUs. Bottom: Relative size of different scaling solutions. Each HBM stack is counted as one die.}
    \label{fig:hardware_scaling}
    \Description{The top row shows Hopper H200, Rubin, and projected Rubin Ultra packages. The bottom row compares the footprints of an AMD MI300X, a Cerebras WSE-3, and an illustrative panel.}
    \vspace{-8pt}
\end{figure}

Modern computers are composed of multi-chip heterogeneous packages. A package houses one or more individually manufactured dies and provides the connection to the rest of the system. A substrate is the base layer that supports power and signal routing to and between them. Limitations on die size and heterogeneous resource demands have pushed toward larger packages. Integrating more compute and memory within a package keeps data movement local and minimizes the latency and energy costs of external communication. This trend is evident across modern processors~\cite{choquette2023hopper, smith2024mi300x}, as shown in Figure~\ref{fig:hardware_scaling}. However, accommodating additional silicon is insufficient alone, leading to multi-chiplet architecture initiatives~\cite{oca2025architecture, arm2026fcsa}. The adoption of larger packages raises a question: how far can we extend the integration boundary while preserving the tight coupling of computation and memory?

%\section{A LARGER INTEGRATION BOUNDARY}

Historically, the cost and complexity of large packages led industry to pursue individually packaged chips on printed circuit boards (PCBs)~\cite{tummala2004advancedpackagingsop}. However, a package can occupy $18\times$ the area of a die, with ball grid array pitches up to $33\times$ those of an interposer's microbumps~\cite{pal2018packagelessprocessors}, leading to lower placement and routing density. Moreover, large PCBs can exceed standard rack sizes and suffer from signal integrity issues. Cerebras’ Wafer-Scale Engine (WSE)~\cite{lie2024waferscale} integrates cores, SRAM, and interconnect on a whole wafer. However, monolithic integration constrains its composition, maintaining fixed proportions of compute and on-wafer memory. Consequently, Cerebras relies on external memory to store weights during large-model training~\cite{lie2024waferscale}. 

Developments in substrate manufacturing and fine-pitch interconnects are making it feasible to extend package-based assembly to a larger scale~\cite{huang2021cowos, hou2023tsmsreticlelimit, mahajan2016emib}. Similarly, panel-level packaging~\cite{braun2014foplp, kim2018foplp} offers the flexibility to combine independently manufactured dies. Compared with conventional organic substrates, emerging substrate materials offer reduced warpage across larger areas~\cite{mccann2014flipchiponglass}. Communication and interoperability then turn this larger integration space into an architectural opportunity. Optical interconnects provide a path to high-bandwidth communication over longer distances, while open standards support cross-vendor interoperability~\cite{dassharma2022ucie}. These developments allow us to treat the panel as the foundation of a computer.

\section{PANEL-SCALE COMPUTING}
\label{sec:panel_scale_computing}\label{sec:benefits}

Every boundary along the hierarchy of packages, boards, servers, and racks imposes bandwidth mismatches and energy cliffs. Panel-scale computing collapses these layers onto a shared substrate. By bringing more components within one assembly, it establishes the panel as the primary communication and management domain.

The panel, however, becomes a computer when its hardware is co-designed with the software that manages it.
The panel is assembled like a chip package, scales like a rack, but operates like a single computer.
%
%\section{PANEL-SCALE COMPUTING BENEFITS}
%
%
Treating the panel as the boundary of a single machine opens a new paradigm for computing infrastructure. The system can be composed of hardware ratios tailored to workloads, while advances in electrical and photonic interconnects allow these resources to cooperate as one system.

Conventional accelerators compose compute and memory into fixed proportions within each package, forcing systems to scale both in lockstep. Panel-scale relaxes this constraint. Independently manufactured and tested components from different vendors and process technologies can be combined in proportions suited to workload requirements. Memory capacity can be increased without a proportional increase in computation or redesigning individual accelerator packages. The design objective shifts from maximizing individual package performance to maximizing useful system throughput per unit area or power.

\begin{figure}[tbp]
    \centering
    \includegraphics[width=\linewidth]{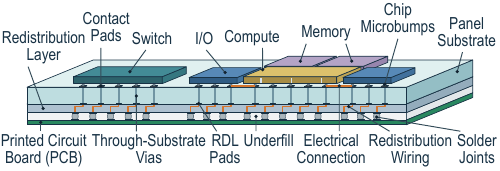}
    \caption{Subsection of a panel assembly composed of heterogeneous dies on a multi-layer substrate.}
    \label{fig:chiplet_stacked}
    \Description{Cross-section showing switch, I/O, compute, and memory dies above a layered substrate and printed circuit board, with vias, pads, solder joints, and redistribution wiring.}
    \vspace{-8pt}
\end{figure}

Panel-scale computing extends the high-bandwidth domain. Optical interconnects can alleviate the signaling and reach limits of electrical traces across large distances, sustaining high bandwidth density and efficiency. Communication becomes an integral part of the co-design of the computer with its workload rather than inherited through conventional datacenter networking infrastructure.

Within a unified resource management domain, compilers and runtime systems can organize resources around workload requirements rather than the physical hierarchy of the machine. Computation placement, memory allocation, and network configuration can be jointly optimized across the panel. A panel may operate as one large computer or be partitioned into independent groups for concurrent workloads. With reconfigurable connectivity, the logical organization of these resources can evolve as workload requirements change, without altering their physical placement.

Lastly, panel-scale enables easier access to computing infrastructure. Running large AI workloads today often pushes institutions toward hyperscale or co-located data centers. Conventional clusters require too much space and power to operate on premises. Designing small and energy efficient panel-scale systems makes local hosting practical and supports sovereign and secure AI initiatives. Organizations can retain full control over proprietary models and sensitive data inside their own perimeter.

\section{PANEL-SCALE COMPUTER DESIGN}
Developing a panel-scale computer is a co-design challenge, as the components, the substrate, the network, and the software need to be jointly considered. We explore one architecture, illustrated in Figure~\ref{fig:chiplet_stacked}, built around a heterogeneous substrate, with a high-bandwidth network and a separate network supporting system management.

A defining element of a panel-scale system is the heterogeneous use of its substrate. Different layers of the substrate can be used for different purposes such as electrical or optical routing. In the architecture considered here, optical links carry high-bandwidth traffic across the panel. Electrical redistribution layers and through-substrate vias then support power delivery and management-related signals. An accelerator with electrical interfaces could connect directly to its local memory and through an electrical-to-optical I/O chiplet (e.g., TeraPHY~\cite{meade2019teraphy}) to the network, whereas future designs may include a photonic interface directly.

The choice of accelerator determines the scale and performance of the panel. Larger accelerators tend to provide greater compute and memory per device, but occupy more area and draw more power that could otherwise support memory or processors. Many efficient accelerators may be attractive when the workload is capable of utilizing them.

In AI workloads, some operations require frequent exchanges within a tightly coupled group~\cite{shazeer2017outrageously}, whereas others benefit from independently parallelized processes. The network must support these different patterns without physical changes. While both electrical packet switches (EPS) and optical circuit switches (OCS) enable such functionality, OCS are lower power and scale better in bandwidth. While OCS reconfiguration times used to limit their adoption, recent nanosecond-scale reconfigurable OCS~\cite{ballani2020sirius} are an opportunity for AI workloads.

\begin{figure}[tbp]
    \centering
    \includegraphics[width=\linewidth]{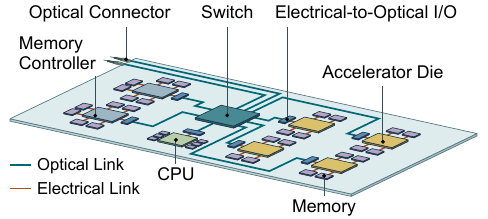}
    \caption{An example of a panel-scale system consisting of accelerators, memory, switches, and management.}
    \label{fig:panel_allocation}
    \Description{A central switch links accelerator dies, memory controllers, and a CPU. The diagram distinguishes optical paths from short electrical connections.}
    \vspace{-9pt}
\end{figure}

From a software perspective, a panel-scale system presents new opportunities, with ultra-low latency access to all devices and a unified view of operation. While in a typical AI system, a CPU will control every 4 to 16 accelerators, in a panel-scale system a CPU can potentially control all accelerators.  This dramatically changes the way scheduling and orchestration are done. A compiler or runtime needs to determine which devices cooperate on an operation and where the state they require should reside, presenting opportunities for innovation. These choices also influence data transfers that the network fabric must support. While reconfiguring the network is beneficial, the change must be coordinated with execution and justified by the work that follows.

A critical part of a feasible panel-scale design is power delivery and cooling. These influence the selection of chiplets and how densely the assembly can be populated. Lateral power delivery occupies panel area. Vertical power delivery frees surface area, but requires low-resistance power paths. Cooling must remove heat from a nonuniform collection of components. Immersion cooling is an attractive option as it does not require individually fitted cold plates, which may be impractical in many-chiplet designs~\cite{randall2024immersion}.

\section{AN EXAMPLE 256-ACCELERATOR PANEL-SCALE COMPUTER}
\label{sec:results}

In this section, we present an analytical panel-scale design that integrates $256$ accelerators on a server-size panel (Figure~\ref{fig:panel_allocation}). We adopt the radix and power budget of a commercially available optical circuit switch~\cite{calient2022ocs} and use silicon photonic switches to estimate the occupied area on the panel~\cite{seok2019wafer}. We additionally model a shared memory pool composed of memory controllers and high-bandwidth memory (HBM) stacks. Our analytical model uses publicly available specifications to illustrate trade-offs and not a commercial product.

\begin{figure}[tbp]
    \centering
    \includegraphics[width=0.95\linewidth]{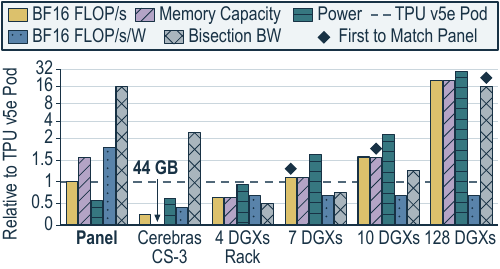}
    \vspace{-1em}
    \caption{System metrics normalized to a 256-chip TPU v5e pod.
    Diamonds mark the smallest number of H100 DGX systems required
    to match the panel's metrics.}
    \label{fig:panel_comparison}
    \Description{Seven DGX systems match compute, ten match memory, and 128 match bisection bandwidth.}
    \vspace{-8pt}
\end{figure}

The accelerators are modeled using TPU v5e-like accelerators~\cite{google2026tpuv5e} for their compactness and power efficiency. Google's public $256$-chip v5e pod serves as a baseline. We compare against NVIDIA H$100$~\cite{choquette2023hopper} and Cerebras CS-3, a system built around the WSE-3 wafer-scale processor~\cite{lie2024waferscale}, both of which use process nodes similar to that of the v5e. We estimate the power consumption of each system using publicly available information. Figure~\ref{fig:panel_comparison} compares peak dense compute, memory, power, and bisection bandwidth. We exclude newer rack-scale systems such as NVIDIA's GB200 NVL72~\cite{nvidia2026gb200hardware}, as it draws nearly $120~\mathrm{kW}$ per rack, presenting power and cooling concerns for a panel.

The panel matches the $256$-chip v5e pod's peak BF16 throughput of $50.4$~PFLOP/s, yet its modeled power is $44.2\%$ lower. Compared with a four-system DGX H100 rack, the panel provides $59\%$ more peak BF16 throughput at $39.9\%$ lower modeled power, requiring seven DGX systems to match its compute. The panel reaches $2.05$~TFLOP/s/W, about $1.8\times$ the v5e pod's and $2.6\times$ the DGX rack's. The modeled power ($24.54$~kW) is comparable to the CS-3's ($27$~kW), and both fall within immersion cooling limits~\cite{chang2024immersion}. The memory pool adds $2.3$~TB of capacity, providing $1.56\times$ the memory capacity of the TPU v5e pod and $145.5\times$ that of the WSE-3's on-wafer SRAM. Assuming two bytes per BF16 parameter, weight capacity reaches $3.2$ trillion parameters. Bisection bandwidth becomes particularly important for all-to-all traffic induced by expert parallelism in MoE models. The network provides $25.6$~TB/s of unidirectional bisection bandwidth, excluding pooled memory connectivity. This represents $16\times$ the bisection bandwidth of the pod and $6.24\times$ the WSE-3's~\cite{miyajima2025cerebras}. Matching this bandwidth requires $128$ DGX H100 systems with a nonblocking fabric and $400$~GB/s of unidirectional inter-DGX bandwidth per system.

\section{CHALLENGES \& OPPORTUNITIES}
Our comparison illustrates the resources a panel-scale computer could provide. However, manufacturing and operating challenges remain. Realizing these capabilities requires existing computer architectures and system software to evolve.

There are several standardization efforts, from Universal Chiplet Interconnect Express (UCIe) for a common die-to-die interface, to the Open Chiplet Atlas (OCA)~\cite{oca2025ecosystem} for interoperability across hardware and software layers. However, building a panel-scale system from existing heterogeneous devices and avoiding vendor lock-in remains a challenge.

The former also requires maturing of manufacturing processes; moving from dozens to thousands of chiplets. Support for optical communication in the panel~\cite{fang2026electricalphotonicinterconnects, hsueh2025panel, bergman2025opticalio} and mechanisms for increased reliability and resilience are required.

Managing the panel as one computer creates opportunities for new execution models. The challenge is to simplify programming without hiding the locality and communication costs that determine performance.
Furthermore, disaggregating pooled memory from accelerators turns the panel into a large-scale non-uniform memory access (NUMA) system. From a security perspective, heterogeneous components that can access shared resources create an enlarged attack surface, requiring strict access control implementations.

\section{CONCLUSION}
Advances in packaging and interconnect technology invite us to rethink the boundary of a computer. Panel-scale computing brings the compositional freedom of rack-scale systems into a tightly integrated assembly without requiring monolithic wafer-scale integration. It turns scale-out networks into scale-up networks, offering compute and memory density coupled with increased energy efficiency. The next generation of computing systems may emerge not only by scaling outward, but by scaling inward.

\section*{Acknowledgments}
This work was funded by the Advanced Research + Invention Agency (ARIA) project GLASS (NACB-PR01-P04). We thank Nick McKeown, Sundararajan Renganathan and Steven Chien for early contributions and Pankaj Kukkal for his feedback. We acknowledge using Oxford's ARC facility\footnote{\url{https://doi.org/10.5281/zenodo.22558}}.

\balance
\bibliographystyle{ACM-Reference-Format}
\bibliography{refs}
\end{document}